\documentclass[]{pasj02} 
\usepackage[switch,mathlines]{lineno} 

\jyear{2026}
\Received{}
\Accepted{}

\begin{document} 

\title{200 GHz Band Heterodyne Mixer Based on a Series-Connected Array of SIS Junctions for Radio Telescope and Atmospheric Radiometer}

\author{
 Taku \textsc{nakajima},\altaffilmark{1,2,3}\altemailmark\orcid{0000-0002-8467-5691} \email{nakajima\_tac@rs.sus.ac.jp} 
 Chihaya \textsc{kato},\altaffilmark{2,3}\orcid{0009-0001-1131-692X}
 Tomofumi \textsc{yamaguchi},\altaffilmark{2,3}
 Gemma \textsc{mizoguchi},\altaffilmark{2,3}
 Yumi \textsc{fujii},\altaffilmark{4,5}$^{,\dag}$
 Naoki \textsc{akiyama},\altaffilmark{2,3}
 Kouta \textsc{zengyou},\altaffilmark{2,3}
 Ryusei \textsc{yoshimura},\altaffilmark{2,3}
 Kazuji \textsc{suzuki},\altaffilmark{2}
 Akira \textsc{mizuno}\altaffilmark{2}
 Yasunori \textsc{fujii},\altaffilmark{5}
 Shohei \textsc{ezaki},\altaffilmark{5}\orcid{0000-0002-0009-0363}
 Akihira \textsc{miyachi},\altaffilmark{5,6}
 Takafumi \textsc{kojima},\altaffilmark{5}\orcid{0000-0001-7949-6528}
 Wenlei \textsc{shan},\altaffilmark{5}\orcid{0000-0003-4035-2513}
 and
 Yoshinori \textsc{uzawa},\altaffilmark{5}\orcid{0000-0002-5483-7688}
}

\altaffiltext{1}{Department of Mechanical and Electrical Engineering, Faculty of Engineering, Suwa University of Science, \\
5000-1 Toyohira, Chino, Nagano 391-0292, Japan}
\altaffiltext{2}{Institute for Space-Earth Environmental Research,  Nagoya University, \\
Furo-cho, Chikusa-ku, Nagoya, Aichi 464-8601, Japan}
\altaffiltext{3}{Graduate School of Engineering,  Nagoya University, \\
Furo-cho, Chikusa-ku, Nagoya, Aichi 464-8603, Japan}
\altaffiltext{4}{Department of Physics,  Nagoya University, \\
Furo-cho, Chikusa-ku, Nagoya, Aichi 464-8602, Japan}
\altaffiltext{5}{National Astronomical Observatory of Japan, \\
2-21-1, Osawa, Mitaka, Tokyo 181-8588, Japan}
\altaffiltext{6}{Institute of Space and Astronautical Science, JAXA, \\
3-1-1 Yoshinodai, Chuo-ku, Sagamihara, Kanagawa 252-5210, Japan}


\maketitle

\begin{abstract}
A wideband and wide dynamic range heterodyne mixer receiver operating in the 200 GHz band was developed using a series-connected array of superconductor-insulator-superconductor (SIS) junctions, a multi-stage microstrip line (MSL), and a coplanar waveguide (CPW) impedance-matching circuit. The measured receiver noise temperature in the double-sideband mode, with an intermediate frequency range of 4--12 GHz, was below $\sim$50 K for the target local oscillator (LO) frequency range of 192---238 GHz, and below $\sim$100 K for the standard WR-4 waveguide range of 170--260 GHz. The minimum noise temperature was approximately 25 K at around 225 GHz, which is the most commonly used LO frequency for observing isotopologues carbon monoxide emission lines ($^{12}$CO, $^{13}$CO, and C$^{18}$O; $J$ = 2--1). The saturation level of the four-array junction mixer, corresponding to the input signal power, was measured using a newly developed gain compression measurement system based on the variable-load temperature method. The gain compression for 298 K blackbody radiation at an LO frequency of 225 GHz was estimated to be 1.0$\pm$0.5\%, which agrees with theoretical predictions. The newly developed SIS mixer was installed on a millimeter-wave atmospheric radiometer at Syowa Station, Antarctica, where it successfully detected multiple molecular emission lines in the 200 GHz band simultaneously.
\end{abstract} 

\section{Introduction}
\footnotetext[$\dag$]{Deceased 2015 July 6}
An SIS tunnel junction mixer is commonly used in heterodyne receiver systems operating in the millimeter and sub-millimeter bands. The working principles and advantages of the SIS mixer were theoretically described by \citet{tuc79} and \citet{tuc85}. Since then, this technology has been widely employed in observational instruments across various scientific fields, including radio astronomy, atmospheric science, and molecular spectroscopy. For example, the Atacama Large Millimeter/sub-millimeter Array (ALMA), the largest international radio interferometer located in the Atacama highlands of Chile, operates across a frequency range of 84--950 GHz. This coverage is achieved using eight cartridge-type receivers (ALMA receiver bands 3 to 10) based on SIS mixer technology (e.g., \cite{cla08, asa14, bel18, edi04, mah12, sek08, bar08, uza13}).

The 200-GHz ($\lambda\sim$1.3 mm) band is a critical frequency range for scientific research due to the presence of major molecular lines, such as the carbon monoxide ($^{12}$CO $J$ = 2--1; rest frequency = 230.538 GHz) rotational transition and its isotopologues. In the East Asian millimeter-wave receiver community, the SIS device for the 200-GHz band, based on the parallel-connected twin junction (PCTJ) structure \citep{nog95}, has been widely adopted. This device, designed in 2003 for observational demonstrations with the Japanese prototype telescope of the ALMA Test Facility (ATF; S.\ Asayama et al. 2003\footnote{ALMA Memo 481\\$\langle$https://library.nrao.edu/public/memos/alma/main/memo481.pdf$\rangle$.}), is utilized in various instruments. Examples include the 60-cm survey telescope (AMANOGAWA telescope; \cite{nak07}), the Osaka Prefecture University (OPU) 1.85-m telescope \citep{oni13}, the 6-m telescope at the Seoul Radio Astronomy Observatory (SRAO; \cite{lee13}), the Greenland Telescope (GLT; \cite{han18}), the NANTEN2 4-m telescope \citep{nis20}, and laboratory spectroscopy systems such as Spectrometer Using Superconductor Mixer Receiver (SUMIRE; \cite{wat21}). These instruments employ 200-GHz band receivers equipped with the PCTJ circuit SIS device.

Although our existing PCTJ-type 200-GHz band SIS mixer offers high conversion gain and low receiver noise, its radio frequency (RF) coverage is limited \citep{nak07}. The frequency band of this device was specifically designed to observe CO molecular lines, with the center frequency aligned with the rest frequency of $^{12}$CO. Laboratory measurements of the receiver noise temperature ($T_{\rm rx}$) in the double-sideband (DSB) mode indicate that the fractional bandwidth, where the noise level is less than five times the quantum limit (h$\nu/$k) is only approximately 10\% around 230 GHz. While this bandwidth is sufficient for a receiver dedicated to observing $^{12}$CO and its isotopologues, it is inadequate for broader applications. In addition, the number of series-connected SIS junctions ($N$) in the PCTJ structure is only two. Since the saturation power is proportional to $N^{2}$ \citep{tuc85}, it is essential to develop a device incorporating a series array of SIS junctions with a larger $N$ to improve linearity performance.

In this study, we developed a new wideband and low-saturation SIS device for the 200-GHz band, designed to support receivers for various applications. Section 2 details the circuit design of the SIS device, including the waveguide probe antenna, RF impedance-matching circuit, and series-connected SIS junctions. Section 3 presents the laboratory measurement results, focusing on the receiver noise temperature and saturation performance of DSB mixers. Finally, Section 4 demonstrates the capabilities of the new 200-GHz band SIS device by showcasing observational spectra of atmospheric molecules obtained using a millimeter-wave atmospheric spectroradiometer.

\section{Design of the SIS mixer}
To design the SIS mixer, the RF band was optimized to be as wide as possible to accommodate a variety of applications. The standard WR-4 waveguide (1.092 $\times$ 0.546 mm), covering a frequency range of 170--260 GHz, was selected as the input for the split-block waveguide mixer unit. The target RF frequency range was set to 180--250 GHz, corresponding to a LO range of 192--238 GHz with a 12 GHz intermediate frequency (IF), based on our scientific objectives. Given that the primary targets, atmospheric molecular lines, are concentrated in the higher frequency range ($\sim$230--250 GHz; \cite{nak20}), the center of the RF band frequency was slightly shifted to higher frequencies, as described below.  

To design and simulate the characteristics described in this section, we employed electromagnetic analysis using HFSS software\footnote{ANSYS HFSS $\langle$https://www.ansys.com/products/electronics/ansys-hfss$\rangle$} and circuit synthesis and simulation using Genesys software\footnote{Keysight Genesys $\langle$ https://www.keysight.com/us/en/products/software/pathwave-design-software/pathwave-rf-synthesis-software.html $\rangle$.}.

\subsection{Waveguide probe antenna}
\begin{figure}
\begin{center}
\includegraphics[width=80mm]{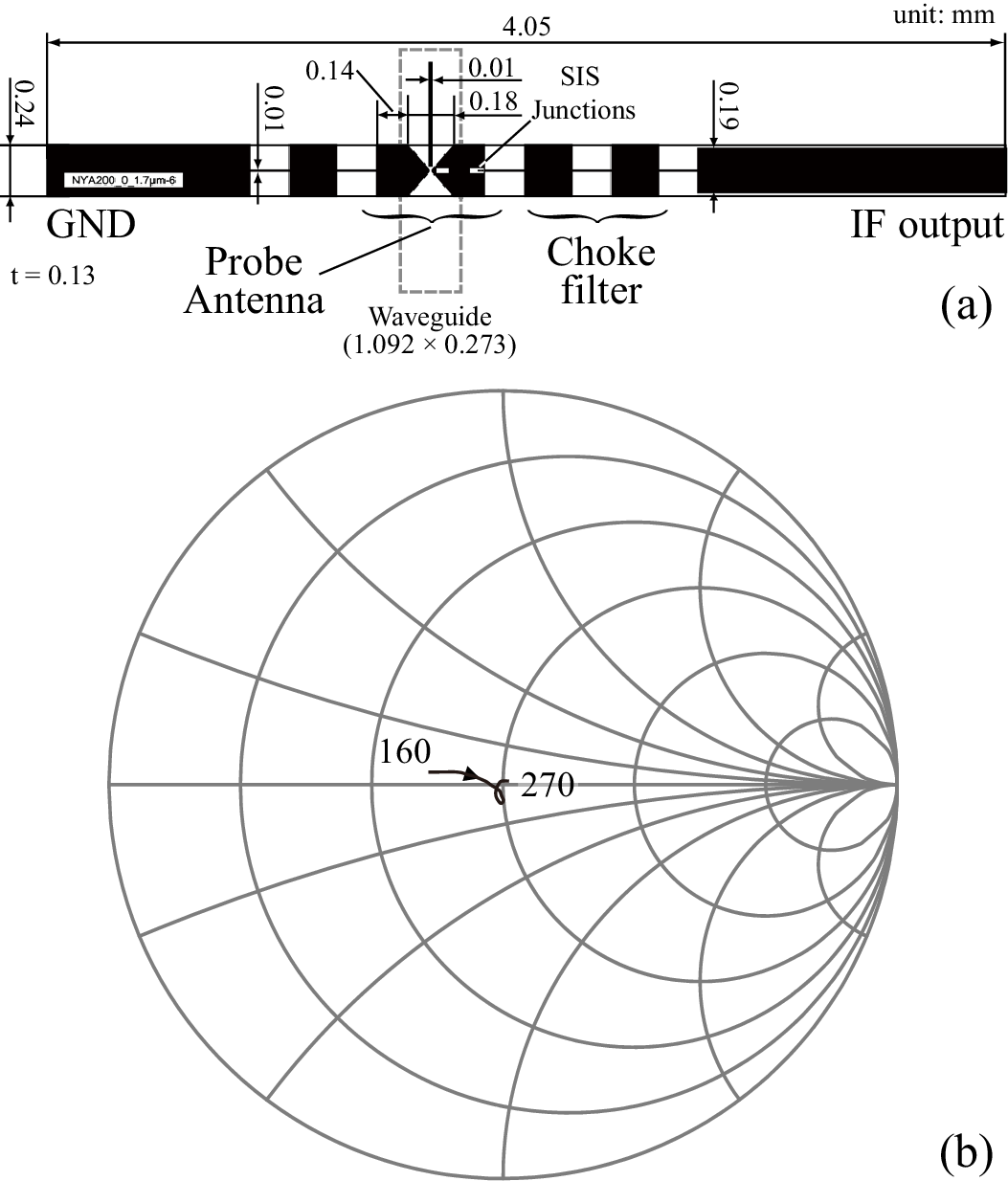}
\end{center}
\caption{(a) Top view of SIS chip: Feed point is located at the center of a double-sided bowtie-type probe antenna, positioned at the center of reduced-height waveguide. (b) Feed-point impedance of probe antenna: Impedance is shown on a Smith chart, normalized to 90 $\Omega$, across the frequency range of 160--270 GHz. {Alt text: One schematic image and one Smith chart.}
}
\label{fig:probe}
\end{figure}

The design of the waveguide mixer unit, mixer chip, and probe antenna follows the same approach as in a previous study on the PCTJ-type 200-GHz band mixer (a picture of the mixer unit is shown in \cite{nak07}). Impedance matching at the feed point between the input waveguide and the probe antenna in the existing design is suitable for the target frequency range in this study. Therefore, maintaining compatibility with the existing waveguide mixer units is essential to support current users.

The design of the SIS mixer chip and the impedance matching, as represented on the Smith chart, are shown in Figure~\ref{fig:probe}(a) and (b), respectively. The SIS mixer chip measures 0.24 $\times$ 4.05 $\times$ 0.13$^{t}$ mm and is fabricated on a quartz substrate. The RF/LO input waveguide is tapered from WR-4 to a half-reduced height (1.092 $\times$ 0.273 mm) for impedance transformation. The depth of the backshort structure is 0.06 mm, and the distance from the backshort wall to the feed point is 0.234 mm. In this design, the feed-point impedance is 90 $\Omega$. The calculated return loss from the input waveguide to the feed point exceeds 25 dB across the 170--270 GHz frequency range.

\subsection{RF impedance-matching circuit}
\begin{figure}
\begin{center}
\includegraphics[width=80mm]{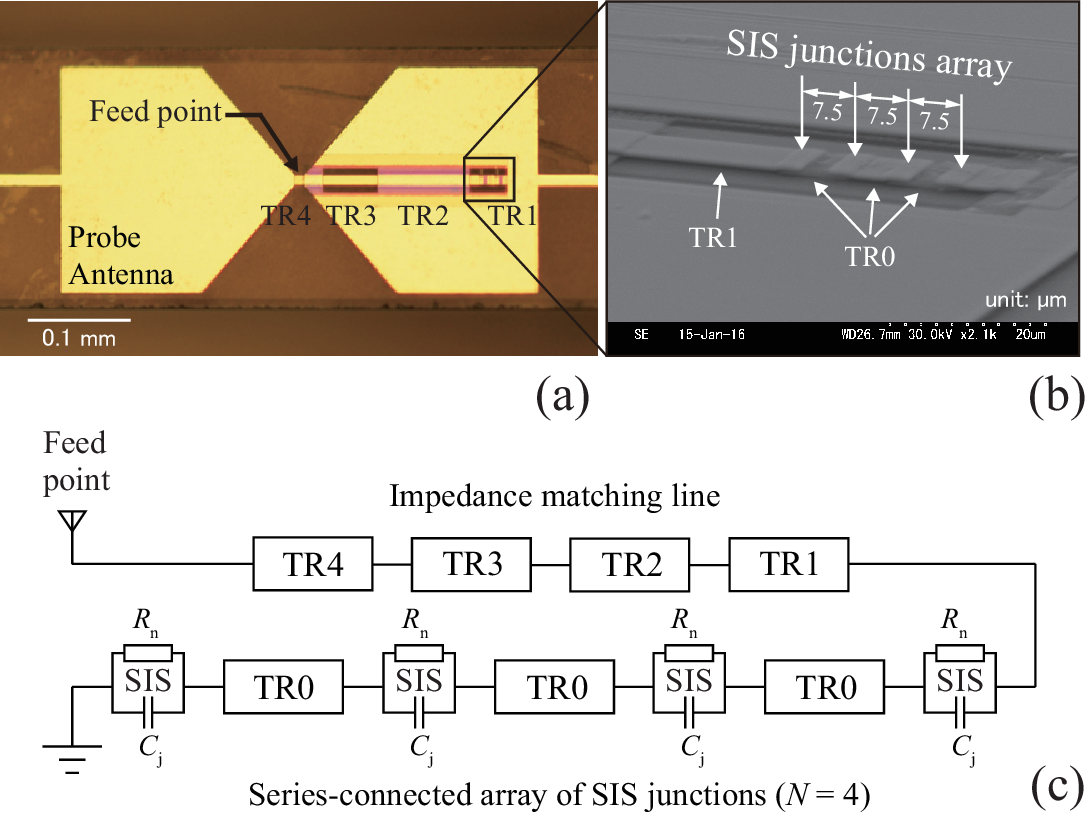}
\end{center}
\caption{(a) Optical microscope image of the probe antenna and tuning circuit connecting the feed point to the SIS junction array. (b) Scanning electron microscopy image showing part of the SIS junction array. (c) Electrical circuit model of matching circuit, comprising four transmission lines: TR1 and TR3 are high-impedance CPWs, while TR2 and TR4 are low-impedance MSLs. {Alt text: Two pictures and one block diagram of electrical circuit.}
}
\label{fig:impline}
\end{figure}

The RF impedance-matching circuit is located between the feed point (the center of the bowtie probe antenna) and the SIS junctions array (Figure~\ref{fig:impline}(a)). The circuit design is based on our previous work on a lower-frequency range 100-GHz band \citep{nak19}, employing a multi-stage microstrip line (MSL) and coplanar waveguide (CPW) transition. The equivalent circuit is shown in Figure~\ref{fig:impline}(c). TR1 and TR3 represent CPW (high-impedance lines, $\sim$90$\Omega$), whereas TR2 and TR4 represent MSL (low-impedance lines, $\sim$10$\Omega$). Wideband impedance matching is achieved by alternately arranging the CPW and MSL, with the optimal line lengths determined through numerical calculations. Details are provided in Table~\ref{tab:lines}.

In this circuit, discontinuity planes exist at the boundaries between the MSL and CPW due to differences in cross-sectional structures and fabrication processes (see Figure 4 in \cite{nak19}). These discontinuities introduce an effective length extension at the boundaries attributed to parasitic components. Electromagnetic analysis calculated the extension length at the boundary to range from 1.7$^{\circ}$ to 2.3$^{\circ}$ of the electrical length within the 190--260 GHz frequency range. To account for this, the physical lengths of the TR1 and TR3 CPW lines were reduced by approximately 4--5 $\mu$m at each end. The corrected lengths are provided in the fourth and fifth columns of Table~\ref{tab:lines}.

\begin{table*}
 \tbl{The lengths of planar lines in the RF matching circuit.}{%
 \begin{tabular}{lccccc}
  \hline
  Line & \multicolumn{2}{c}{designed length} & & \multicolumn{2}{c}{corrected length} \\
      \cline{2-3}
      \cline{5-6}
  & electrical (deg) & physical ($\mu$m) & & electrical (deg) & physical ($\mu$m)\\
  \hline 
TR1 (CPW) & 14.98 & 33.75 & & 11.09 & 24.98 \\
TR2 (MSL) & 60.76 & 88.95 & & 60.76 & 88.95 \\
TR3 (CPW) & 23.60 & 53.16 & & 18.40 & 41.46 \\
TR4 (MSL) & 11.85 & 17.35 & & 11.85 & 17.35 \\
  \hline
\end{tabular}}\label{tab:lines}
\end{table*}

\subsection{Series-connected SIS junctions}
The series-connected array of SIS junctions significantly improved the linearity characteristics of the SIS mixer. According to previous theoretical studies, the saturation power level of an SIS mixer is proportional to the square of the number of junctions, $N$ \citep{tuc85}. In this study, we designed an array junction device with $N$ = 4. The gain compression, a quantitative measure of SIS mixer saturation, is expected to be reduced to one-quarter of that observed in the PCTJ ($N$ = 2) circuit.

The RF bandwidth ($\Delta\omega$) is determined by the $\omega R C$ product, where $R$ represents the junction normal-state resistance ($R_{\rm N}$) and $C$ is the junction specific capacitance. Based on the relationship $\omega R C = \omega/\Delta \omega \propto \omega/J_{\rm c}$, this product was chosen to be 3.1 at the frequency of 237.5 GHz, with the junction critical current density ($J_{\rm c}$) set at 3.9 kA cm$^{-2}$. Note that optimum source impedance ($R_{\rm opt}$; \citet{ker98}) and equivalent capacitance were applied to $R$ and $C$, respectively, in this calculation. Using quantum mixer theory calculations with the SIS Mixer Analyzer (SISMA; W. Shan \& S. C. Shi, 2007, private communication), the size of the single junction, target $R_{\rm n}$, and $C_{\rm j}$ were calculated to be 1.6 $\mu$m, 20.73 $\Omega$, and 0.132 pF, respectively (Figure~\ref{fig:impline}(c)).

Each SIS junction is connected by a short CPW line with a length of 7.5 $\mu$m (Figure~\ref{fig:impline}(b)). \citet{ton13} emphasized the importance of accounting for the effect of these interconnecting lines. Based on equivalent circuit calculations, we determined that the frequency shift caused by the interconnecting lines could be corrected by subtracting the total length of the three TR0 lines (7.5 $\times$ 3 = 22.5 $\mu$m) from the length of TR1 in this circuit. As a result, the final length of TR1 was adjusted to 2.48 $\mu$m.

\begin{figure}
\begin{center}
\includegraphics[width=80mm]{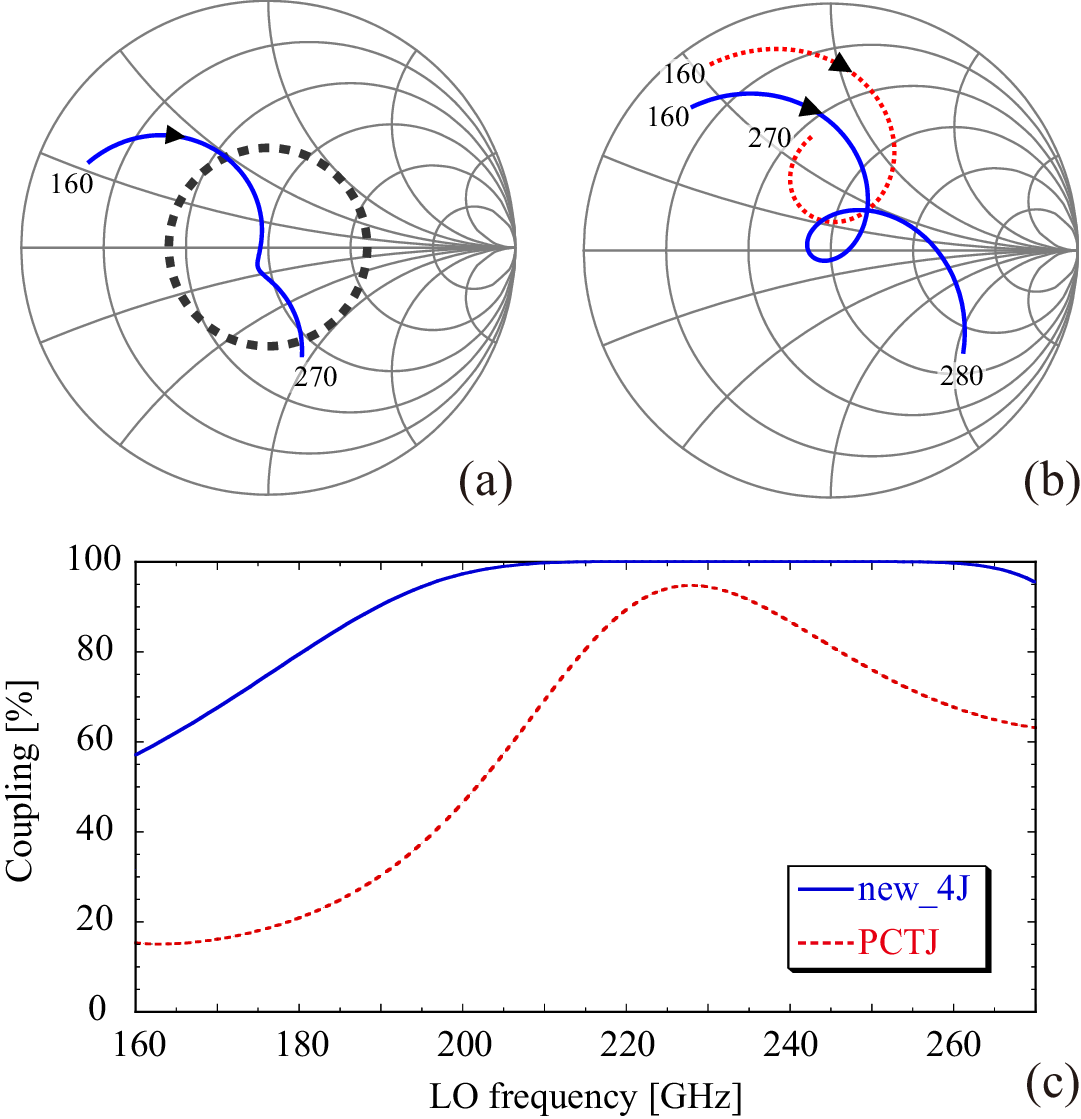}
\end{center}
\caption{(a) Embedding impedances viewed from the SIS junction array side. (b) Impedance of the circuit as seen from the feed point. Both analytical frequency ranges cover 160--270 GHz. The dashed circle in (a) represents the magnitude of the reflection coefficient, $|\rho|$ $\leq$0.4, and the dashed line in (b) Corresponds to the existing PCTJ circuit (refer to Section 1 for details on this device). (c) Simulated coupling efficiency corresponding to the LO frequency. The solid line represents the new array junction device, while the dashed line represents the PCTJ circuit device. {Alt text: Two Smith charts and one line graph. In the lower panel, the x-axis shows the local oscillator frequency from 160 to 270 gigahertz, and the y-axis shows the coupling efficiency from 0 to 100 percent.}
}
\label{fig:smith}
\end{figure}

We calculated the frequency characteristics of the new 4-junction SIS mixer using Genesys software. The impedances, as viewed from the SIS junction and the feed point, are shown in Figure~\ref{fig:smith}(a) and (b), respectively.

In Figure~\ref{fig:smith}(a), the center of the impedance on the Smith chart represents the point where the SIS junction achieves the lowest noise temperature. Additionally, for impedances located within a circle of radius 0.4, as indicated by the dashed line in Figure~\ref{fig:smith}(a), the SIS mixer demonstrated acceptable performance in terms of both noise temperature and gain \citep{ker95}. The design prioritizes performance at higher frequencies to meet scientific requirements.

In Figure~\ref{fig:smith}(b), the center of the impedance in the Smith chart is the feed impedance of 90 $\Omega$ (see Section 2.1). Figure~\ref{fig:smith}(c) shows the LO signal coupled through the impedance-matching circuit to the SIS junctions. If the coupling is 100\%, all the input signals are fed to the SIS junctions without reflection. We calculated the reflection coefficient ($S_{11}$) between the feed point and SIS junctions and estimated the coupling ($1-|S_{11}|^{2}$). The PCTJ circuit, represented by the dashed line, is also shown in Figure~\ref{fig:smith}(b) and (c) for comparison. As a result, the new 4-junction multi-stage circuit matches a wider frequency range than the existing PCTJ circuit.

\section{Gain compression}

\subsection{Measurement system}
Several methods have been proposed in previous works to measure the gain compression of an SIS mixer. Measuring the gain compression corresponding to a broadband noise signal input is crucial, as the amplitude calibration of an SIS mixer receiver typically relies on one or two fixed temperature loads as black-body radiation sources.  \citet{ker02}\footnote{Also in Kerr, A. R., ALMA Memo 401, 2002\\$\langle$http://legacy.nrao.edu/alma/memos/html-memos/alma401/memo401.pdf$\rangle$} outlined a calculation method for determing gain compression in an SIS mixer with a broadband noise signal input, while \citet{ker03}\footnote{Also in Kerr,  A. R. et al., ALMA Memo 460.1, 2003\\$\langle$http://legacy.nrao.edu/alma/memos/html-memos/alma460/memo460-1.pdf$\rangle$} introduced the injected continuous wave (CW) method for gain compression measurement. This CW method was subsequently used to evaluate the performance of ALMA receivers, as reported by \citet{sat08} and \citet{asa14}. In addition, \citet{ton09}, \citet{fuj13}, \citet{cla14}, and \citet{bar15} proposed slightly different methods for measuring gain compression.

In this study, we adopted the variable-load method described by \citet{ton09}. This method uses two different temperature loads---room temperature and liquid nitrogen temperature---along with a wire grid placed in front of the receiver feed horn. Although the configuration of this measurement system is simple, it enables straightforward and direct measurement of gain compression corresponding to the broadband noise signal input at arbitrary temperatures between the two load temperatures.

\begin{figure}
\begin{center}
\includegraphics[width=80mm]{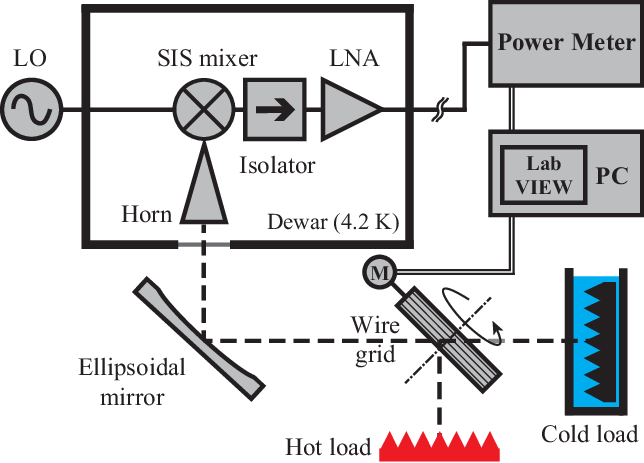}
\end{center}
\caption{Block diagram of the gain compression measurement system: The target SIS mixer was put in the dewar at a temperature of 4.2 K. The RF section before the horn included an ellipsoidal mirror, a rotating wire grid, and two temperature loads at different temperatures. The IF power was measured using a power meter, with the measurement timing synchronized to the stepping motor of the wire grid, which was controlled by a PC. {Alt text: One block diagram.}
}
\label{fig:gc_dia}
\end{figure}

We developed a measurement system, the block diagram of which is shown in Figure~\ref{fig:gc_dia}. The SIS mixer, serving as the device under test (DUT), was installed in the receiver dewar at a temperature of 4.2 K, along with a cryogenic isolator and a low-noise high-electron-mobility transistor (HEMT) amplifier. The RF input setup, positioned before the horn, included a mirror, a wire grid, and two temperature loads, as described in detail in the following subsection. The output (IF signal) power of the mixer, fltered through a frequency tunable narrow band-pass filter (bandwidth$\sim$50 MHz) located outside the dewar, was measured using a power meter. The data recording timing was synchronized with the rotation of the wire grid, which was controlled via LabVIEW software\footnote{Emerson NI LabVIEW $\langle$https://www.ni.com/en/shop/labview.html$\rangle$}.

\begin{figure}
\begin{center}
\includegraphics[width=80mm]{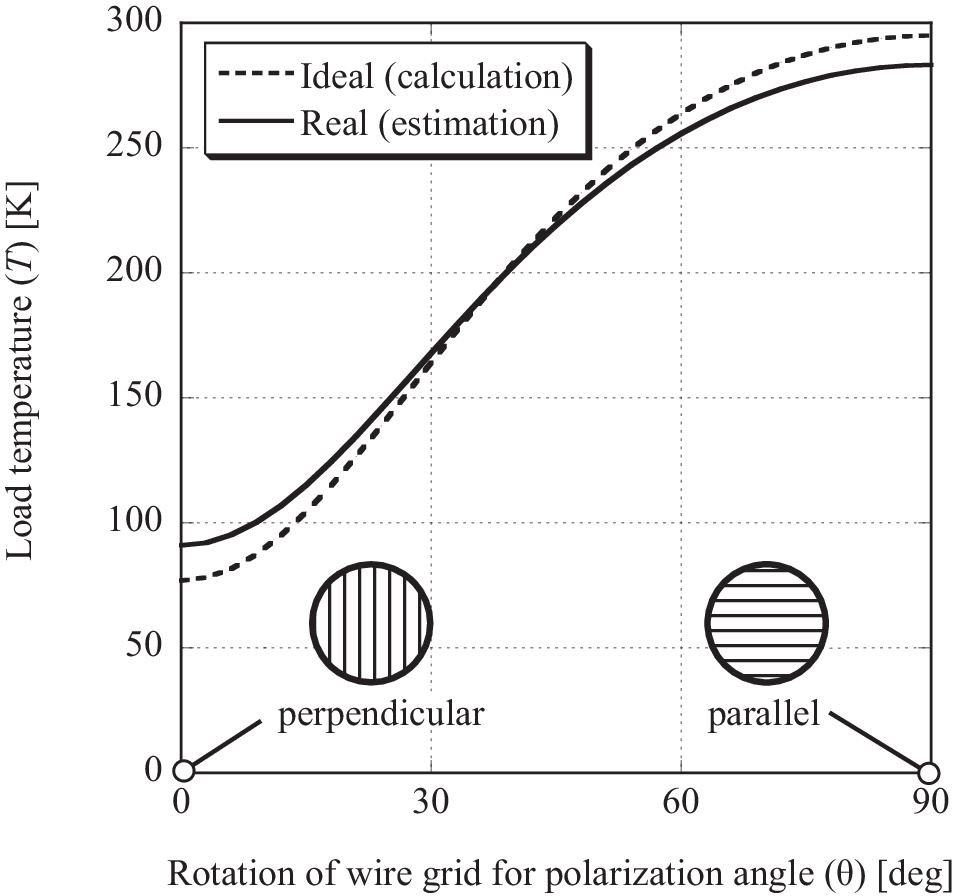}
\end{center}
\caption{The load temperature ($T$), as viewed from the receiver, corresponds to the rotation angle ($\theta$) of the wire grid. At 0$^{\circ}$ and 90$^{\circ}$ the wire directions are perpendicular and parallel, respectively, to the rectangular waveguide in the receiver. The solid line represents the actual temperature accounting for propagation losses, while the dashed line shows the ideal temperature in the absence of propagation losses. {Alt text: One line graph. The x-axis shows the angle from 0 to 90 degree, and the y-axis shows the temperature from 0 to 300 kelvin.}
}
\label{fig:gc_temp}
\end{figure}

\subsection{Optics design}
As shown in Figure~\ref{fig:gc_dia}, the ellipsoidal mirror is positioned before the RF window to focus the Gaussian beam from the horn. The beam waist of the reflected beam is located at the wire grid. The distances from the horn to the mirror and from the mirror to the wire grid are 80 mm and 380 mm, respectively. The beam radius at the wire grid was designed to be 11 mm at 200 GHz.

The wire grid serves as an optical element of the polarizer, and functions as a variable power combiner, merging black-body radiation from a hot load at room (ambient; $\sim$298 K) temperature and a cold load at liquid nitrogen temperature (77 K). By adjusting the wire grid angle, a range of load temperatures ($T$) from 77 K to 298 K was achieved, as determined by the following equations.
\begin{equation}
 T = 77 \cos ^{2}(\Psi) + 298 \sin^{2}(\Psi),
\label{eq 1}
\end{equation}
\begin{equation}
\Psi = \arctan(\frac{\sin\theta}{\cos\theta \cos\phi}).
\label{eq 2}
\end{equation}
Here $\theta$ represents the rotation angle of the wires in the polarization direction of the single-polarization receiver, and $\phi$ is the fixed angle of the wire grid element relative to the horizontal axis ($\phi$ = 45$^{\circ}$). However, this calculated temperature range assumes ideal conditions without propagation losses in the hot or cold load paths. Based on measurements of insertion loss and coupling efficiency of the wire grid, the actual temperature range was estimated to be 91.1 K to 283.3 K. Therefore, any input temperature to the SIS mixer can be adjusted within this temperature range with this measurement system (Figure~\ref{fig:gc_temp}).

\begin{figure}
\begin{center}
\includegraphics[width=80mm]{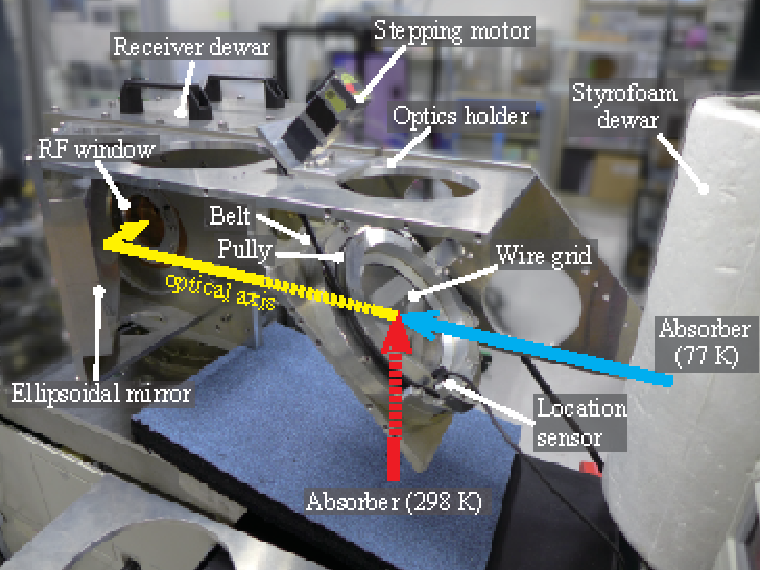}
\end{center}
\caption{Photograph of RF part of gain compression measurement system. {Alt text: One picture.}
}
\label{fig:gc_pic}
\end{figure}

\subsection{Fabrication and assembly}
An ellipsoidal mirror and a wire grid were designed and fabricated at the Technical Center of Nagoya University. The mirror, originally designed for the larger propagation beam of the 100 GHz band, measures 160$\times$200 mm to achieve an edge level of $-$30 dB at 80 GHz. The effective diameter of the wire grid is 50 mm, resulting in an edge level of approximately $-$45 dB at 200 GHz for this beam size. The wire used for the grid, originally intended for a wire-electrical discharge machine, was made of tungsten with a diameter of 20 $\mu$m. The spacing between wires was 60 $\mu$m (T. Kawai et al., 2009, private communication).

Figure~\ref{fig:gc_pic} illustrates the complete optical structure. The mirror and wire grids were mounted at 45$^{\circ}$ relative to the optical axis of the aluminum holder. The wire grid is rotatable via a belt-drive mechanism operated by an off-axis stepping motor. The cold load, consisting of an absorber and liquid nitrogen within a cylindrical Styrofoam dewar, was positioned along the straight optical axis. A hot-load (room-temperature) absorber was placed beneath the wire grid. While this configuration requires careful handling to prevent condensation on the surface of the Styrofoam, reflections from the liquid nitrogen surface do not affect the input signal level (e.g., \cite{ker03}).

\begin{figure*}
\begin{center}
\includegraphics[width=160mm]{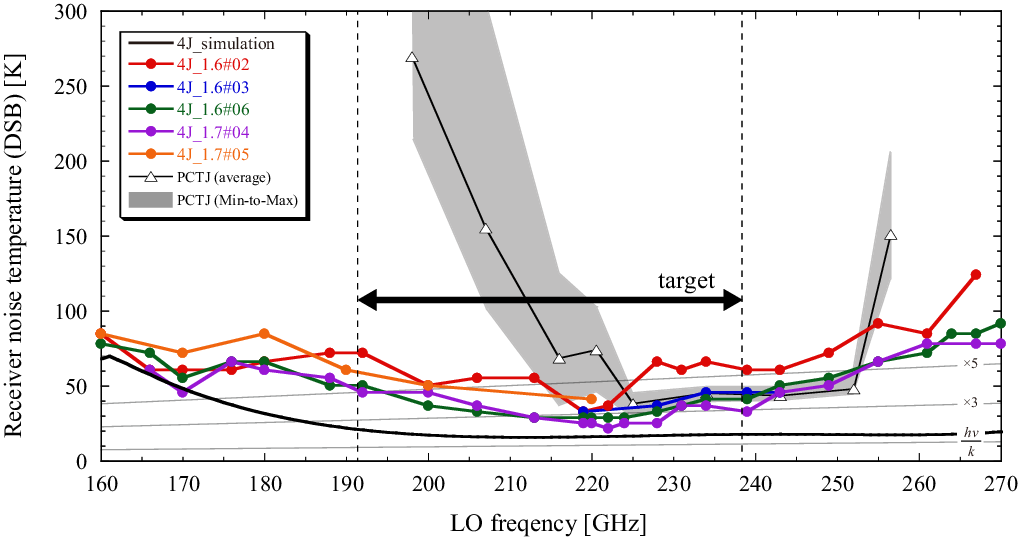}
\end{center}
\caption{The receiver noise temperature in the DSB mode was measured across the frequency range of 160 GHz to 270 GHz. The bold line represents the calculated values obtained from the SISMA simulation, while the plots indicate the measurements of six individual mixers using the newly developed array junction devices ($N$ = 4). These devices include two different SIS junction sizes: 1.6 and 1.7 $\mu$m. PCTJ devices were measured independently in seven mixers. The open triangles represent the average values, while the and shaded region indicates the range from minimum to maximum values (see Section 1 for details on this device). The three thin lines at the bottom of the graph correspond to the $\times$1, $\times$3, and $\times$5 quantum noise limits. {Alt text: One line graph. The x-axis shows the local oscillator frequency from 160 to 270 gigahertz, and the y-axis shows the noise temperature from 0 to 300 kelvin. There are seven lines. One line represents the calculation results of a simulation, the other one line shows the measurement results of the existing PCTJ devices, another five lines show the measurement results of the newly developed devices.}
}
\label{fig:trx}
\end{figure*}

\section{Evaluation of the mixer performance}

\subsection{Receiver noise temperature}

The frequency response of $T_{\rm rx}$ in the DSB mode was measured using the standard Y-factor method with a power meter for a 4--12 GHz IF output signal. Figure~\ref{fig:trx} shows the $T_{\rm rx}$ values for the newly developed four-connected array SIS junction mixers, corresponding to LO frequencies ranging from 160 to 270 GHz. Although the responses varied slightly among the mixers, the values were generally within 3--5 times the quantum noise limit in the target frequency range (192--238 GHz). The values were below 50 K in the 200--239 GHz range and below 75 K in the 165--250 GHz range. The minimum value was approximately 25 K at around 225 GHz, comparable to the performance of the existing PCTJ device.

We successfully developed a wideband SIS mixer and compared its performance with that of a PCTJ device. However, the measured $T_{\rm rx}$ values were higher than those predicted by simulation, particularly in the higher LO frequency range. A possible explanation for this discrepancy is a frequency shift toward lower frequencies relative to the circuit design, likely caused by an inaccurate estimation of the effective length extension and/or the interconnecting line effect (see Sections 2.2 and 2.3). Additionally, the degradation trend of $T_{\rm rx}$ at lower frequencies was more gradual than predicted by the calculation (see Figures~\ref{fig:smith}(c) and ~\ref{fig:trx}). To achieve further optimization, analytical experiments using simplified planar circuits are necessary.

\subsection{Gain compression}

\begin{figure}
\begin{center}
\includegraphics[width=80mm]{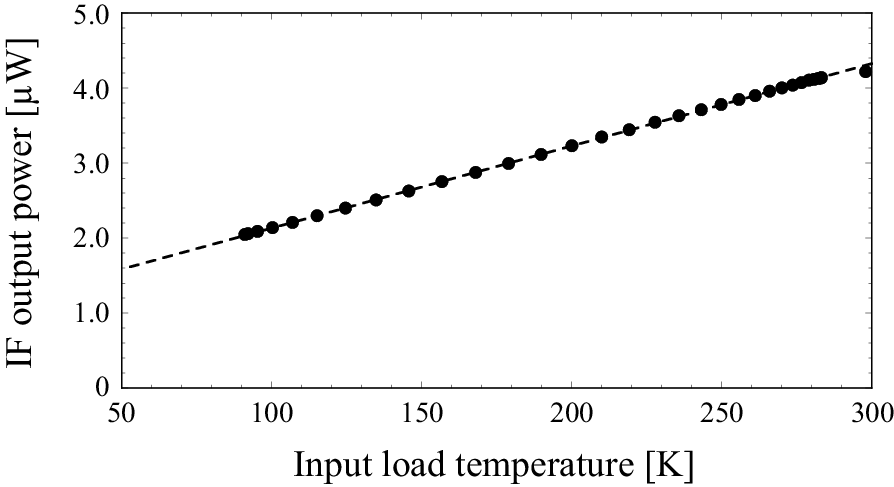}
\end{center}
\caption{As an example of IF output power change depending on input load temperature for existing PCTJ-type mixer using our measurement system, the IF output power was observed to vary with input load temperatures ranging from 91.1 K to 283.3 K (see Section 3.2). The data point at 298 K was obtained by placing a hot load in front of the horn. The dashed line represents a linear fitting curve. In this example, the gain compression was calculated to be 1.8\%. {Alt text: One line graph. The x-axis shows the temperature from 50 to 300 kelvin, and the y-axis shows the measured output power from 0 to 5.0 microwatt.}
}
\label{fig:gc_all}
\end{figure}

\begin{figure}
\begin{center}
\includegraphics[width=80mm]{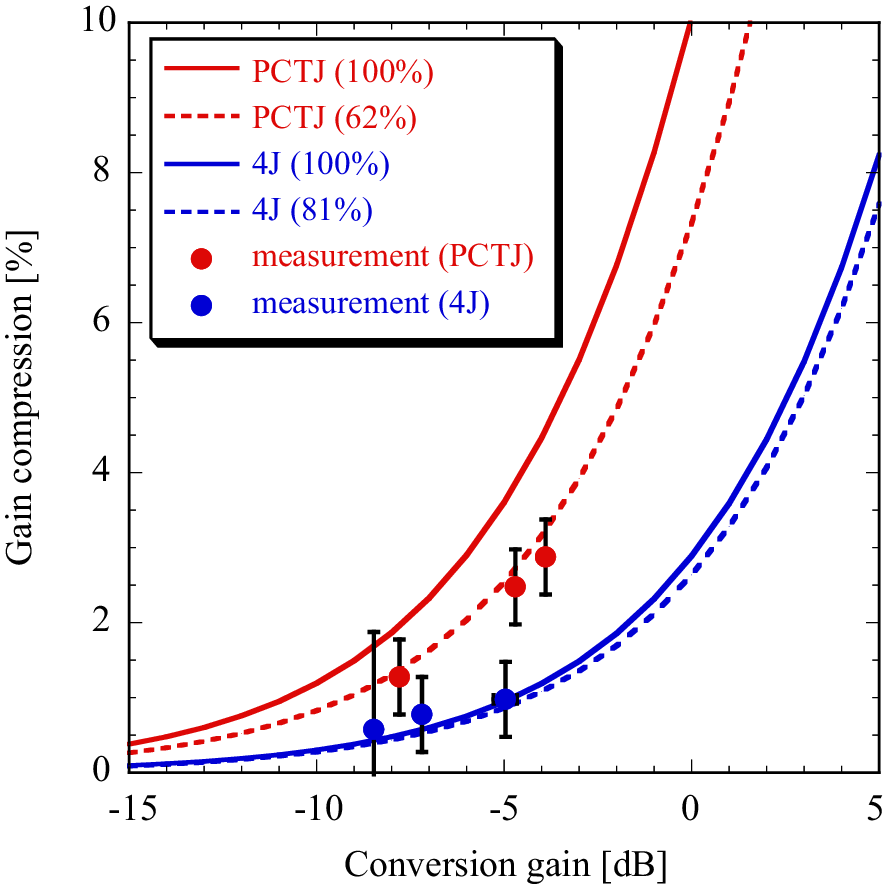}
\end{center}
\caption{Calculated and measured gain compressions corresponding to mixer conversion gain: The calculations are based on the equation proposed by \citet{ker02}. The solid and dashed lines represent the RF bandwidth of $0.4 \times f_{\rm LO}$, estimated from the coupling efficiency (see Figure~\ref{fig:smith}(c)). The error bars in each measurement plot indicate the standard deviation of repeated measurements. {Alt text: One line graph. The x-axis shows the gain from $-$15 to 5 decibel, and the y-axis shows the compression from 0 to 10 percent.}
}
\label{fig:gc_meas}
\end{figure}

Gain compression was measured at an LO frequency ($f_{\rm LO}$) of 225 GHz, a frequency commonly used to observe CO ($J$ = 2--1) and its isotopologues molecular lines (e.g., \cite{nak07}). Figure~\ref{fig:gc_all} shows an example of gain variation as a function of input load temperature, measured using our system. From this plot, the non-saturated mixer gain is determined by fitting the data in the lower temperature range (e.g., $<$ 150 K), while the compression value at 298 K is derived from the rightmost point on the graph.

The measured and calculated values of gain compression for the new mixer ($N$ = 4) and the PCTJ-type mixer ($N$ = 2) are presented in Figure~\ref{fig:gc_meas} corresponding to the conversion gain. The predicted values were calculated using the equation described by \citet{ker02}. In this study, the RF bandwidth for an ideal mixer is assumed to be $0.4 \times f_{\rm LO}$. However, the RF bandwidth of the actual mixer may be narrower due to the frequency characteristics of the coupling (see Figure~\ref{fig:smith}(c)). The calculated values for both ideal and real cases are shown in Figure~\ref{fig:gc_meas}.

For the measurement results, the conversion gain was estimated based on the difference between the total receiver system gain, measured using the Y-factor method, and the IF circuit gain, determined using the shot noise effect of the SIS mixer (e.g., \citet{sha04}). However, the conversion gain calculated by this method includes the transmission loss before the SIS junction, such as losses from the optics and RF circuit of the measurement system, leading to slight offsets in the resultant values. To address this, the plots were adjusted along the horizontal axis to best fit the expected calculated curves. It is important to note that the relative values of all measurements for both mixers remain accurate. As a result, it was confirmed that the gain compression of the new mixer was approximately 2.5 times lower than that of the existing mixer for the same conversion gain, consistent with calculations. For instance, the gain compressions of the new and existing mixers were measured to be 1.0$\pm$0.5\% and 2.5 $\pm$0.5\%, respectively, at around the maximum gain of $-$5 dB.

\section{Applications and test observation}

\begin{figure}
\begin{center}
\includegraphics[width=80mm]{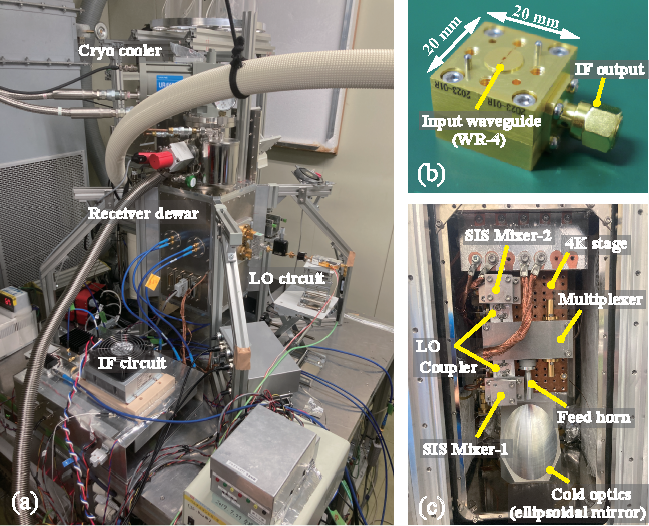}
\end{center}
\caption{(a) Millimeter-wave atmospheric spectroradiometer at Syowa Station, Antarctica. (b) DSB mixer block. (c) 4 K cooled stage in the receiver dewar. Currently, the system includes two SIS mixers, as two different frequency channels of the multiplexer are used for monitoring observations. {Alt text: Three pictures.}
}
\label{fig:syowa}
\end{figure}

\begin{figure*}
\begin{center}
\includegraphics[width=160mm]{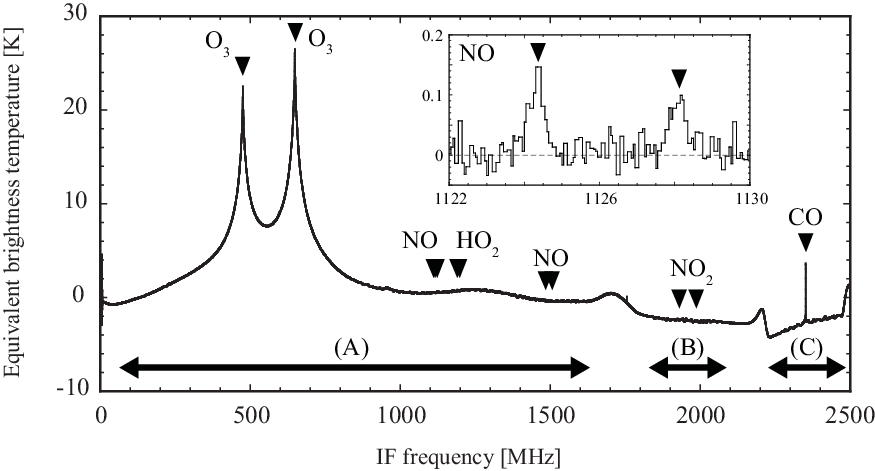}
\end{center}
\caption{Example of an observational spectrum in Antarctica using a new array SIS junction mixer: This spectrum was obtained using a millimeter-wave atmospheric spectroradiometer equipped with the new array SIS junction mixer. The horizontal axis represents the intermediate frequency (IF) after two downconversions. The data in the frequency bands labeled (A), (B), and (C) correspond to RF frequency of 249.5--250.1 GHz, 247.3--247.5 GHz, and 230.3--230.5 GHz, respectively. To apply the LO to the mixer ($f_{\rm LO}$ = 239 GHz), the signals from these three frequency bands were combined in the IF circuit for input into a digital spectrometer with a 2500 MHz bandwidth. The inset displays an enlarged view of the NO hyperfine structure spectra at around 250.4 GHz. {Alt text: Two line graphs. In the large graph, the x-axis shows the intermediate frequency from 0 to 2500 megahertz, and the y-axis shows the brightness temperature from $-$10 to 30 kelvin. In the insert graph, the x-axis shows the intermediate frequency from 1122 to 1130 megahertz, and the y-axis shows the brightness temperature from $-$0.05 to 0.2 kelvin.}
}
\label{fig:syowa_spe}
\end{figure*}

This four-series-connected array junction mixer was integrated into the receiver of a millimeter-wave atmospheric spectroradiometer at Syowa Station, Antarctica (Figure~\ref{fig:syowa}). The receiver system incorporates newly developed components, including two mixers based on this design, a waveguide-type multiplexer \citep{nak20}, and a superconducting dual-band band-pass filter \citep{sak23}. With these advancements, monitoring observations of multiple atmospheric molecular lines in the 200 GHz band began in July 2022. The targeted molecules include ozone (O$_{3}$; 249.789 GHz and 249.962 GHz), nitrogen monoxide (NO; $\sim$250.4 GHz and $\sim$250.8 GHz), hydroperoxy radicals (HO$_{2}$; $\sim$250.5 GHz), nitrogen dioxide (NO$_{2}$; $\sim$247.4 GHz), and carbon monoxide (CO; 230.538 GHz). Figure~\ref{fig:syowa_spe} presents a typical observational spectrum obtained on September 3, 2022. The data were collected over an integration time of 6 hours, starting at 18:00 LT.

In the future, this mixer is planned for use in receivers across a wide range of research fields. Potential applications include the NANTEN super-CO survey as legacy (NASCO) receiver on the NANTEN2 submillimeter telescope at the Atacama highlands, Chile (e.g., \cite{nis20}); the SUMIRE for laboratory spectroscopy (e.g., \cite{wat21}); and the dark-photon observing system for un-explored radio-range (DOSUE-RR) receiver for dark photon dark matter searches (e.g., \cite{kot23}; \cite{ada24}).

\section{Conclusions}

In this study, we developed a series-connected array of SIS junction devices for a heterodyne DSB mixer operating in the 200 GHz band, building on the technology previously developed for the 100 GHz band \citep{nak19}. Since the wavelength in this band is shorter than that in the previous work, careful consideration of the effective length extensions at the boundary plane between the MSL and the CPW in the multi-stage impedance-matching circuit was crucial. To address this, the lengths of the CPW lines were reduced by approximately 4--5 $\mu$m at each end to correct for the RF-matching frequency shift.

Four series-connected SIS junction arrays were used ($N$ = 4). At the same conversion gain, the gain compression is expected to be reduced to approximately one-quarter of that in the existing PCTJ device ($N$ = 2). Based on the measurement results, the gain compressions at 298 K of the new and existing mixers are 1.0$\pm$0.5\% and 2.5 $\pm$0.5\%, respectively, at a maximum conversion gain of $-$5 dB. This improvement is consistent with calculations that account for the frequency characteristics of the RF response in both mixers.

A new gain compression measurement system was designed and fabricated based on the variable-load method described by \citet{ton09}. This method employs two different temperature loads---room temperature and liquid nitrogen temperature---and a wire grid positioned before the receiver feed horn. It enables straightforward and direct measurement of gain compression corresponding to broadband noise signal input at arbitrary temperatures between the two load extremes. In this study, the input temperature range was continuously varied from 91.1 K to 283.3 K by rotating the wire grid angle and extended to 298 K by directly injecting room-temperature radiation.

The receiver noise temperature in the DSB mode was measured using the standard Y-factor method, considering the total power in the 4--12 GHz IF range. These values were within 3--5 times the quantum noise limit in the target frequency range of 192--238 GHz. The noise temperature remained below 50 K in the 200--239 GHz range and below 75 K in the 165--250 GHz range. The minimum noise temperature was approximately 25 K at around 225 GHz.

The new SIS mixer was installed in a millimeter-wave atmospheric spectroradiometer in Antarctica and has been used for long-term monitoring of minor constituents in the middle atmosphere since July 2022. Furthermore, this device is anticipated to serve as a receiver in a wide range of research fields, including atmospheric science, radio astronomy, molecular spectroscopy, and dark matter search projects in the near future.

\begin{ack}
The authors express their gratitude to Ryuji Fujimori and Toshihide Kawai at the Technical Center, Nagoya University, for designing the photomask of the new SIS device and providing a submillimeter wire grid. We also acknowledge Takashi Noguchi at the Advanced Technology Center (ATC), National Astronomical Observatory of Japan (NAOJ), for his valuable support and discussions. A part of this study was conducted using ATC resources at NAOJ under the collaborative development research project from FY2014 to FY2022. A part of this study was carried by using the HFSS software on the computational resources of the Center for Integrated Data Science, Institute for Space-Earth Environmental Research, Nagoya University.
\end{ack}

\section*{Funding}
 This research was supported by the CASIO Science Promotion Foundation. Additionally, part of this research was supported by a Grant-in-Aid for Scientific Research (B) from the Japan Society for the Promotion of Science (JSPS), KAKENHI, Grant Number JP20H01971.

%

\end{document}